\documentclass[11pt]{article}
\usepackage[a4paper,margin=1.1in]{geometry}
\usepackage[cp1251]{inputenc}
\usepackage[english]{babel}
\usepackage{amsmath}
\usepackage{amsthm} 
\usepackage{amssymb}
\usepackage{amsfonts}
\usepackage{graphicx}
\usepackage{xcolor}
\usepackage[colorlinks]{hyperref}
\usepackage{paralist}

\newcommand\orcidicon[1]{\href{https://orcid.org/#1}{\includegraphics[scale=0.02]{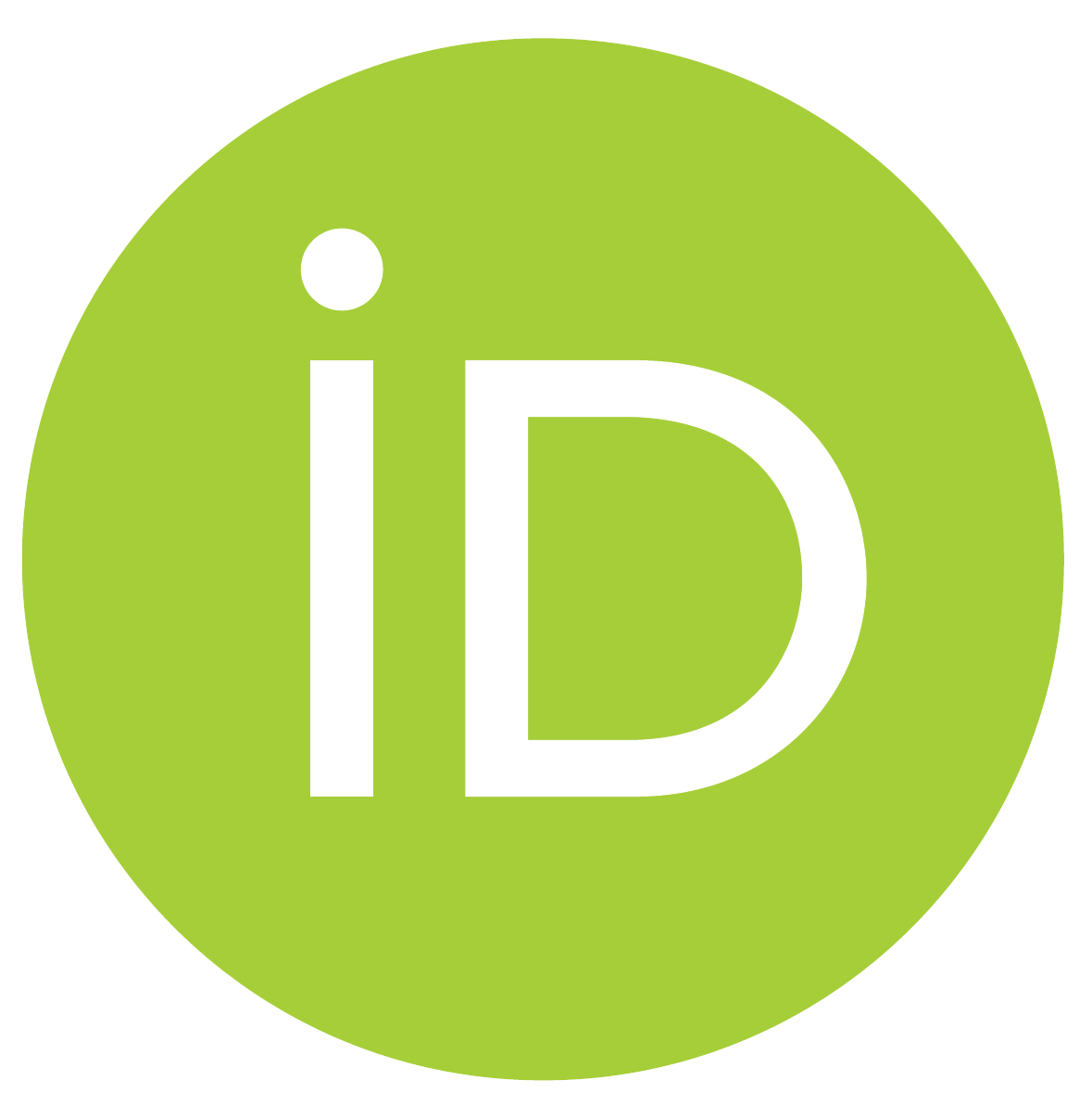}}}

\newtheorem{lemma}{Lemma}
\newtheorem{theorem}{Theorem}
\newtheorem{definition}{Definition}

\newtheorem{proposition}{Proposition}

\hypersetup{linkcolor=blue,filecolor=black,urlcolor=blue, citecolor=blue}

\title{\Large Facility location problem with soft uniform capacities on paths and 
	trees\footnote{ The study was carried out within the framework 
		of the state contract of the Sobolev Institute of Mathematics (project FWNF-2026-0021)}}

\author{O. Y. Tsidulko\orcidicon{0000-0001-9570-8519}\\
	\small Sobolev Institute of Mathematics, Novosibirsk, Russia\\
	\small \texttt{tsidulko@math.nsc.ru}
}

\date{}

\begin{document}

\maketitle

\begin{abstract}
  We consider the network multiple allocation 
	Soft-Capa\-citated Facility Location Problem (Soft-CFLP). 
	In this problem, clients and facilities of several types are located at vertices
	of a given transpor\-tation graph. Each client has an integer demand
	that may be jointly served by several facilities. 
	Facilities of the same type are restricted to a single common vertex 
	and all have the same integer capacity and the same integer opening cost.
	In the soft-capacitated
	setting, any number of facilities of each type may be opened at its
	location. The cost of transporting one unit of product is the shortest-path
	distance between the facility and the client. The goal is to meet
	all client demands while minimizing total opening and transportation
	costs.
	
	We show that, in terms of exact solvability on tree-like graphs, 
	the Soft-CFLP is not substantially simpler than the more thoroughly 
	studied CFLP with hard capacities. 
	Namely, the problem is NP-hard even on single-vertex graphs and 
	admits a pseudopolyno\-mial-time algorithm on graphs of fixed treewidth. 
	For the case of uniform (identical) capaci\-ties, 
	we prove that the problem is NP-hard on trees, 
	but can be solved in polynomial time on paths.\medskip
	
	\noindent{\bf Keywords:}  Facility Location, Soft capacities, 
	Polynomial-time algorithm, NP-hardness, Treewidth, Tree, Path.
\end{abstract}

\bigskip

\section{Introduction}

Facility location problems (FLPs) are a fundamental class of problems 
in operations research. They arise in many application domains, 
including supply chain and logistics network design, 
emergency service plan\-ning, health\-care delivery, 
telecommunications, transportation systems, 
and cluster\-ing in data analysis, where cluster centers can be interpreted 
as facilities serving assigned data points (for an in-depth discussion, see~\cite{LNS15}).  

In the classical Uncapacitated FLP, we are given a set of $n$ clients each 
with a positive demand, a set of $m$ candidate 
facility locations, each with an opening cost, 
and transportation costs for delivering one unit of 
demand from each facility to each client. 
The goal is to choose which facilities to open so as to 
minimize the total opening and transportation cost.  
This problem is long known to be strongly NP-hard~\cite{CNW90} 
and in the general (non-metric) case cannot be 
approximated within a factor better than $O(\log n)$ \cite{Fei98}. 

In the network FLP clients and candidate facility locations 
are associated with vertices of a given edge-weighted transportation graph $G=(V,E)$. 
The cost of serving a unit of demand of a client at $u \in V$ from a facility at
$v \in V$ is defined as the length of a shortest path between~$u$ and~$v$ in~$G$. 
Thus, the graph induces a shortest-path metric on its vertex set, 
and the problem can be viewed as a network-based version 
of the metric facility location problem. 
This setting is closely related to the standard metric formulation, 
where service costs are directly given between candidate 
facilities and clients and satisfy the triangle inequality.

In many real-world applications, facilities have capacity constraints, 
limiting the amount of demand they can serve. 
This leads to the Capacitated FLP (CFLP)
and its main variants: hard-capacitated, 
soft-capacitated and univer\-sal CFLP.  
In the hard- and soft-capacitated variants of CFLP, 
facilities of type~$i$, each with fixed opening cost~$f_i$ and
fixed capacity~$a_i$, can be opened at the 
corresponding location~$v_F(i)$; several types may share the same location. 
In the hard-capacitated case, at most one facility of 
each type can be opened at its location. 
In the soft-capacitated case, an arbitrary number of 
identical copies of facilities of each type can be 
opened, with the opening cost paid for each copy.
The universal facility location problem introduced 
in~\cite{MP03} generalizes both settings 
by treating the capacity~$a_i$ 
of facility~$i$ as a decision variable, with the opening cost 
specified as a function $f_i(a_i)$ of the allocated capacity.

For each of these settings, one can also consider the 
\emph{multiple allocation} (splittable) variant,
where each client can be jointly served by several facilities, 
and the \emph{single allocation} (unsplittable) variant, 
where each client must be assigned to exactly one facility. 
Single allocation CFLPs are computationally harder: 
even for a fixed set of opened facilities and zero transportation costs, 
deciding whether all client demands can be feasibly assigned to the opened facilities 
contains the classical Bin Packing problem, which is strongly NP-hard~\cite{GJ90}. 
In what follows, unless stated otherwise, 
we only focus on the multiple-allocation setting.

In the literature, CFLPs have been extensively studied from the perspective of 
approximation algorithms. We refer the reader to the recent survey~\cite{XZZL25} 
for an overview of approximation algorithms for CFLPs with different capacity constraints 
and allocation variants, as well as related models such as prize-collecting, 
robust, and $k$-level facility location problems. 
Known approximation results suggest that the Soft-CFLP is simpler than the 
hard-capacitated variant. 
In particular,  the Soft-CFLP with unit client demands in general graphs admits 
a 2-approximation algorithm \cite{MYZ06}, while the currently 
best approximation factors for the corresponding hard-capacitated variant 
are~$5$~\cite{BNG12} and $3$ for uniform capacities~\cite{ALB13}. 

From the perspective of polynomial-time solvable cases, 
the most studied variant is the Uncapacitated FLP. It is known to admit 
an $O(n)$-time algorithm on path graphs~\cite{HT91}, 
an $O(n\log n)$-time algorithm on trees~\cite{SF02}, and 
an $O(n^{\text{tw}+1})$-time algorithm on graphs of fixed 
treewidth $\text{tw}$~\cite{Age92,GSK94}, 
where $n$ is the number of graph vertices.  
In contrast, capacitated variants are already NP-hard on very simple graph classes: 
CFLP with hard capacities is NP-hard even on a single-vertex graph~\cite{AGK09}. 

On the other hand, CFLP with \emph{uniform (identical) hard capacities} 
is known to admit an
$O(m^4n^2)$-time algorithm\footnote{In the Appendix, 
we identify an error in several subsequent 
improvements~\cite{AGS22,AGTS22} of this algorithm.} 
on paths~\cite{AGK09}, 
where $n$ is the number of clients and $m$ is the number of facility locations;
however, the problem becomes NP-hard on star trees~\cite{AGTS22}. 
Regarding soft capacities, it is easy to show that the Soft-CFLP is also NP-hard
even on a single-vertex graph (see Section~\ref{sec:NPhard}).
However, to the best of our knowledge, the complexity of 
the Soft-CFLP with uniform capacities, which we refer to as the
Soft-UCFLP, has not been studied on restricted classes of graphs.

In this paper, we show that, in terms of exact solvability on tree-like graphs, 
the Soft-CFLP is not substantially simpler than the CFLP with hard capacities. 
Our main negative result established 
in Section~\ref{sec:NPhard} is that the Soft-UCFLP is NP-hard on trees.
On the positive side, by deriving additional struc\-tural properties of the optimal solutions,
in Section~\ref{sec:path} we prove that the Soft-UCFLP can be solved 
in $O(n^3+n^2m)$ time on paths, which is lower than 
the running time $O(m^4n^2)$ of the known algorithm~\cite{AGK09} 
for the hard-capacitated UCFLP on paths. 
Additionally, in Section~\ref{sec:tw}, 
we show that Soft-CFLP even with non-uniform capacities admits a 
pseudopolynomial-time algorithm on graphs of bounded treewidth.

\section{Preliminaries}\label{sec:statement}

\subsection{Problem Statement}
In the network \emph{multiple-allocation Soft-CFLP}, 
we are given an undirected graph $G=(V, E)$ with 
edge costs $c: E \to \mathbb N\cup \{0\}$, 
$m$ facility types and $n$ clients. 
Each facility type $i\in \{1, \dots, m\}$ 
is associated with a vertex $v_F(i)\in V$, 
and each client $j\in \{1, \dots, n\}$ 
is associated with a vertex $v_C(j)\in V$. 
Several facilities and/or clients may be associated with the 
same vertex of $G$.

For $i \in \{1, \dots, m\}$, an arbitrary number of facilities of type $i$ 
can be opened at $v_F(i)$, each of an 
opening cost $f_i \in \mathbb N \cup \{0\}$ and 
capacity~$a_i \in \mathbb N \cup \{0\}$. 
Each client $j \in \{1, \dots, n\}$ has a demand $b_j \in \mathbb N \cup \{0\}$. 
The cost of transporting a product unit 
from the facility at $v_F(i)$ to the client at $v_C(j)$ 
is defined by $d(v_F(i),v_C(j)) = \sum_{e \in P_{ij}} c(e)$, 
where $P_{ij}$ is the shortest path 
between vertices $v_F(i)$ and $v_C(j)$ in $G$. 

The goal is to find the facility opening 
plan $y=(y_i)$, where $y_i$ is the 
number of open facilities of type $i$, 
and the transportation plan $x=(x_{ij})$, where $x_{ij}$ 
is the amount of product delivered to the client~$j$ 
from the facilities of type~$i$, that satisfies 
all client demands, while the total opening 
and transpor\-tation cost is minimized:
\begin{equation}\label{eq:e1}
\sum\limits_{i=1}^mf_iy_i + 
\sum\limits_{i = 1}^m \sum\limits_{j=1}^n d(v_F(i),v_C(j))
\cdot x_{ij} \rightarrow \min_{x,y},
\end{equation}		
subject to
\begin{gather}\label{eq:e2}
\sum_{i=1}^m x_{ij}=b_j, ~ j  \in \{1, \dots, n\}, \\
\label{eq:e3}
\sum_{j=1}^n x_{ij} \le a_i y_i, ~ i \in \{1, \dots, m\},\\
\label{eq:e4}
x_{ij} \ge 0 , y_i \in \mathbb{N}\cup\{0\}, ~ 
i \in \{1, \dots, m\}, \, j \in  \{1, \dots, n\}.
\end{gather}
Conditions~(\ref{eq:e2}) assure that the demand of 
each client is satisfied, while~(\ref{eq:e3}) stands 
for the total capacity of open facilities 
of type $i$ is not exceeded. 
We will denote by $(y,x)$ a feasible solution 
to the problem, with $y=(y_i)$ and $x=(x_{ij})$.
If $y_i \in \{0,1\}$, we get the hard
capacitated CFLP. If all facility types have the 
same capacity, i.e., $a_i=a$ for all $i\in \{1, \dots, m\}$, 
we refer to the problem as the Uniform Capacitated FLP (UCFLP).

\subsection{Facility Location definitions and properties}

We say that client~$j$ is served from 
facilities of type $i$ in a feasible solution to
(\ref{eq:e1})--(\ref{eq:e4}) if $x_{ij}>0$.
Although (\ref{eq:e1})--(\ref{eq:e4}) 
does not introduce separate variables 
for individual facility copies of the same type,
we will slightly abuse notation 
and refer to these copies as distinct facilities.
An open facility is called \textit{fully utilized} 
if its entire capacity is used,
and \textit{underutilized} otherwise. 
Given a feasible solution to (\ref{eq:e1})--(\ref{eq:e4}),
w.l.o.g. we may assume that, for each $i \in \{1, \dots, m\}$  
there are $\lfloor \sum_j x_{ij}/a_i \rfloor$ fully utilized 
open facilities, and at most one underutili\-zed facility, if 
$\sum_j x_{ij}$ is not a multiple of $a_i$.
Indeed, if two underutilized facilities of the same type 
and, thus, at the same vertex $v_F(i)$, are open, 
their assigned demand can be consoli\-dated into 
one underutilized copy and probably one fully utilized copy, 
without increasing the solution cost. On the other hand, 
given any two underutilized facilities serving the same client, 
possibly of different types, one can always redistribute demand 
from the facility that is farther from the client 
to the closer one, until either one of the two assignments 
drops to zero or one of the facilities becomes fully utilized. 
This yields the following proposition.

\begin{proposition}\label{rem:underutilized-client}
Any optimal solution to (\ref{eq:e1})--(\ref{eq:e4}) can be transformed so that
no client $j$ is served by two underutilized facilities. 
\end{proposition}

\begin{proposition}\label{rem:transport}
For (\ref{eq:e1})--(\ref{eq:e4}), if the integer vector $y =(y_i)$
specifying the number of opened facilities is fixed, then an optimal transportation 
plan $x=(x_{ij})$ can be found in polynomial time by solving a transshipment problem.
Moreover, with fixed $y=(y_i)$, the constraint matrix corresponding to
(\ref{eq:e2})--(\ref{eq:e3}) is totally unimo\-dular, so if all capacities $a_i$ and
demands $d_j$ are integers, there exists an optimal $x=(x_{ij})$
with integer values.
\end{proposition}

\subsection{Graph theory definitions}
All graphs considered in this paper are finite, simple, and undirected. 
For a graph $G=(V,E)$, we denote its vertex set by $V=V(G)$ and edge set by $E=E(G)$. 
We use standard terminology for paths and trees; 
see, e.g.,~\cite{Die17}. 
We recall below the definitions of treewidth and pathwidth used in this paper. 
Graphs of bounded treewidth and pathwidth generalize 
trees and paths in a structural sense.

\begin{definition}\label{def:tw}
A \emph{tree decomposition}~\(\mathbb T=(T,\beta)\)
of a graph~$G=(V(G),E(G))$
consists of a tree~$T$
and a function~$\beta\colon V(T)\to 2^{V(G)}$
that associates each \emph{node}~$x$
of the tree~$T$
with a subset~$B_x:=\beta(x)\subseteq V(G)$,
called a \emph{bag}, such that:
\begin{compactenum}
	\item for each vertex~$v\in V(G)$,
	there is a node~$x$ of~$T$
	with $v\in B_x$,
	\item for each edge~$\{u,v\}\in E(G)$,
	there is a node~$x$ of~$T$
	with $\{u,v\}\subseteq B_x$,
	\item for each~$v\in V(G)$
	the nodes~$x$ with $v\in B_x$
	induce a subtree of~$T$.
\end{compactenum}
The \emph{width} of~$\mathbb T$ is
$w(\mathbb T):=\max_{x\in V(T)}|B_x|-1$.
The \emph{treewidth} of~$G$
is $\text{tw}(G):=\min\{w(\mathbb T)\mid \text{$\mathbb T$ 
	is a tree decomposition of~$G$}\}$.
	\end{definition}
	\noindent For example, if $G$ is a tree with at least one edge, $\text{tw}(G)=1$;  
	if $G$ is a cycle, it is known that $\text{tw}(G)=2$; 
	if $G$ is a complete $n$-vertex graph, $\text{tw}(G)=n-1$. 
	Graphs of treewidth at most $k$ are also known as partial $k$-trees \cite{Bod98}. 
	A \emph{path decomposition} is a tree decomposition 
	whose underlying decomposition tree $T$ is a path. 
	Similarly, the \emph{pathwidth} of a graph is the 
	minimum width of a path decompo\-sition of the graph.

	\section{Hardness results}\label{sec:NPhard}
	
	Recall that in multiple-allocation CFLPs, clients 
	can be jointly served by several facilities. 
	For a multiple-allocation Soft-CFLP with arbitrary capacities, 
	it is easy to show that it is NP-hard even on a single-vertex graph, 
	since it contains the minimization version of the 
	Unbounded Knapsack problem~\cite{KPP04}: 
	facility types correspond to item types, 
	their opening costs to item weights, 
	their capacities to item profits, and the demand of 
	the single client specifies the required total profit.
	However, with uniform capacities the problem becomes 
	more tractable and admits a polynomial-time algorithm on a path, 
	as will be shown in Section~\ref{sec:path}.
	
	We now turn to the main hardness result for trees.
	
	\begin{theorem}\label{thm:NPhard}
Multiple allocation Soft-UCFLP is NP-hard on trees. 
\end{theorem}

\begin{proof} 	
To prove the theorem we propose a polynomial-time reduction from 
the known NP-complete Subset Sum problem~\cite{GJ90}:
given a set of $n>1$ positive integers $w_1 \ge \dots \ge w_n\ge 1$ and an integer value $W\ge 1$, 
the goal is to decide if there is a subset $S \subseteq \{1, \dots, n\}$ such that
\begin{equation}\label{eq:subsetsum}
	\sum_{i \in S} w_i = W.
\end{equation}
Let $I = (w_1, \dots, w_n, W)$ be an instance of the Subset Sum problem. 
W.l.o.g., we assume that $\sum_{i=1}^n w_i > W > w_1$, since if $\sum_{i=1}^n w_i < W$, the answer is trivially ``no''; 
if $\sum_{i=1}^n w_i~=~W$, the answer is ``yes''; if $w_1 > W$, integer $w_1$ can be safely discarded from the input. 
We construct an equivalent instance~$I'$ of the decision version for Soft-UCFLP as follows~(see~Fig.~\ref{fig:NPhard}).	
Let $G~=~(V,E)$ be the input tree with vertices $V = \{u_0\}  \cup \{u_i, v^1_i, v^0_i \mid i = 1,\dots, n\}$ 
and edges $E =~\{\{u_i,u_0\}, \{u_i, v^1_i\}, \{u_i, v^0_i\} \mid i = 1,\dots, n\}$. 
For each $i \in \{1, \dots, n\}$, it is allowed to open facilities at~$v^0_i$ and $v^1_i$ of 
capacity $a= 2W$ and cost  $f(v^0_i)= (w_i+1)W $  and $f(v^1_i)= w_i + (a+1)W$, respectively.
For each $i \in \{1, \dots, n\}$, let there be a client at vertex $u_i$ with 
demand $b(u_i):= a-w_i$, and a client at $u_0$ with demand $b(u_0)=W$. 
For each $i \in \{1, \dots, n\}$, let the edge costs of $\{u_i,u_0\}$,  
$\{u_i, v^0_i\}$ and $\{u_i, v^1_i\}$  be $an$, 
$W$ and $0$, respectively. 	

	\begin{figure}[t] 
	\begin{center}
		\includegraphics{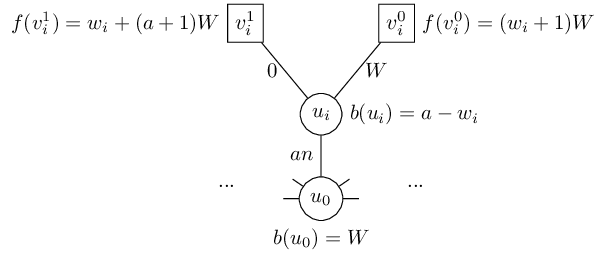}
	\end{center}
	\caption{Hard instance $I'$ of Soft-UCFLP on a tree. Each square denotes a vertex $v$ in which a facility of 
		capacity $a$ can be opened at cost $f(v)$. Each circle denotes a vertex $u$ in which a client 
		of demand $b(u)$ is located. The cost of transporting a unit of product is indicated next to each edge.
	}
	\label{fig:NPhard}
\end{figure}

Below we show that instance $I$ of the Subset Sum 
problem is a ``yes'' instance, if and only if 
there is a feasible solution to the Soft-UCFLP instance~$I'$ 
of total cost at most $F = (2an + n +1)W$.

$(\Leftarrow)$ If $I$ has a solution $S$ satisfying (\ref{eq:subsetsum}), 
consider the following feasible solution to $I'$. 
For each $i \in S$ open one facility at $v^1_i$, 
serve the entire demand $b(u_i) = a-w_i$ of the client at $u_i$ 
from it and send the remaining $w_i$ product units to the client at $u_0$. 
Note that the client demand at $u_0$ is fully satisfied, 
since (\ref{eq:subsetsum}) holds.
For each $i \in \{1, \dots, n\} \setminus S$ open one facility at $v^0_i$ 
and use it only to serve the demand $b(u_i) = a-w_i$ of the client at $u_i$, 
while the rest $w_i$ units of capacity are left unused. 
The total cost of this solution is:
\begin{gather*}
	\sum_{i\in S} \bigl(w_i+ (a+1)W +  anw_i \bigr) \, + 
	\, \sum_{i \not \in S} \bigl( (w_i+1)W +  (a-w_i)W \bigr) = 
	\\ (an+1)\sum_{i\in S} w_i + (an+n) W = (2an + n +1)W = F, 
\end{gather*}
where the second equality is due to (\ref{eq:subsetsum}).

$(\Rightarrow)$ Since the capacities and demands in $I'$ are integers,
by Proposition~\ref{rem:transport}, for any feasible solution to $I'$ 
there is an integer feasible solution of at most 
the same cost. 
Assume that $I'$ has an integer feasible solution $(y^*,x^*)$ of total cost at most~$F$. 
Next we show that this solution must satisfy:
\begin{enumerate}
	\item[(i)] for each $i \in \{1,\dots, n\}$, 
	there is exactly one facility open at $\{v^1_i, v^0_i\}$;	
	\item[(ii)] for each $i \in \{1,\dots, n\}$, 
	the entire demand of the client at $u_i$ is served from~$\{v^1_i, v^0_i\}$.
\end{enumerate}

We first establish (i). Suppose that no facility is open in $\{v_i^1,v_i^0\}$ 
for some $i\in\{1,\ldots,n\}$ in $(y^*,x^*)$. Then, the transportation costs 
of serving the client at $u_i$ is at least $2an(a-w_i)$, and one also needs 
to pay at least $anW$ to serve the client at $u_0$. Hence, the cost of such 
solution can't fit the budget $F$:
\begin{gather*}
	an W + 2an (a-w_i) - F = an W + 2an(a-w_i) - (2an+n+1)W >\\
	anW - (n+1)W   = (2Wn - n -1)W > (2n - n -1)W >0,
\end{gather*}
where $a=2W$ and $w_i < W$  lead to $a-w_i > W$, and $n>1$. 
Thus, there must be at least one facility open at $\{v^1_i, v^0_i\}$ 
for each $i \in \{1,\dots, n\}$.

Now, in $(y^*,x^*)$, for each $i\in\{1,\ldots,n\}$, select one facility 
open in  $\{v_i^0,v_i^1\}$, choosing a facility at $v^1_i$ whenever one is open. 
We claim that its opening cost, together with the transportation cost of 
serving the entire demand of $u_i$ in $(y^*,x^*)$ is at least $(a+1)W.$  
Indeed, if a facility at $v_i^1$ is open, the cheapest way to serve $u_i$ 
is from $v_i^1$ at zero cost, but opening cost at $v_i^1$  alone exceeds $(a+1)W$. 
Otherwise, a facility at $v_i^0$ must be open, and serving $u_i$ 
from any other open facility is at least as expensive as serving it from $v_i^0$. 
Thus, the opening and transportation costs sum to at least 
$(w_i+1)W+(a-w_i)W = (a+1)W$.
Recalling that serving the client at $u_0$ costs at 
least $anW$, we obtain the following lower bound $L$ on the cost of $(y^*,x^*)$:
$$L=anW+\sum_{i=1}^n (a+1)W= 2anW + nW.$$

Now, suppose that in $(y^*,x^*)$ more than one facility is open in $\{v_i^1,v_i^0\}$ 
for some $i \in \{1, \dots, n\}$. Note that if it was possible to serve $u_i$ 
at zero cost from $v^1_i$, it is already accounted for in $L$. 
Therefore, the extra open facility cannot improve the lower bound 
for serving $u_i$ estimated in $L$, but adds the opening cost of at least $f(v_i^0)$.
Hence, the total cost of $(y^*,x^*)$ is at least
$$L + f(v^0_i) \ge (2anW + nW) + (w_iW + W) \ge (2an + n + 2)W > F,$$
a contradiction. 
Thus, exactly one facility is open in each pair $\{v_i^1,v_i^0\}$, proving (i).

To show (ii), suppose that for some $i \in \{1,\dots,n\}$  
a unit of client demand at $u_i$  is served from outside 
of $\{v^1_i, v^0_i\}$, which costs at least $2an = 4Wn$. 
Such solution will not fit the budget $F$, since its total cost is at least:
$$L - W + 4Wn = 2anW +nW -  W + 4Wn > 2anW + nW + 3W > F,$$
where the $(-W)$ term is the upper bound on cost of serving 
a unit of demand at $u_i$, accounted for in $L$.

Finally, since the solution $(y^*,x^*)$ satisfies (i),  
let $S \subseteq \{1, \dots,n\}$ be such that it opens 
one facility at $v^1_i$ for each $i \in S$ and one facility at $v^0_i$ 
for each $i \in \overline{S}:=\{1, \dots,n\} \setminus S$. 
By (ii), the open facility at $\{v^1_i,v^0_i\}$ 
serves the entire demand of the client at $u_i$, and then it is able to send
$\alpha_i \in \{0, 1,\dots, w_i\}$ of its 
remaining capacity to $u_0$, while $\sum_{i=1}^n \alpha_i = b(u_0) = W$.
Since the total cost of $(y^*,x^*)$  is at most $F$, it holds that:
\begin{gather*}
	\sum_{i\in S} f(v^1_i)+ \alpha_i \cdot d(v^1_i,u_0)  \, + 
	\, \sum_{i \in \overline{S}} f(v^0_i) + b(u_i) \cdot d(v^0_i, u_i) 
	+ \alpha_i \cdot d(v^0_i,u_0) =\\
	\sum_{i\in S} (w_i+ (a+1)W+ an\alpha_i ) \, + 
	\, \sum_{i \in \overline{S}} ( (w_i+1)W + (a-w_i)W + (W+an) \alpha_i)  =\\
	\sum_{i\in S} w_i  + \sum_{i \in \overline{S}}\alpha_iW \, + (2an+n)W \le 
	F =  (2an+ n+ 1)W,
\end{gather*}
and thus,
\begin{equation}\label{eq:alpha}
	\sum_{i\in S} w_i  + \sum_{i \in \overline{S}}\alpha_iW \le W.
\end{equation}
It is easy to see that $\alpha_i \ge 1$ for any $i \in \overline{S}$ 
violates~(\ref{eq:alpha}), therefore, $\alpha_i = 0$ for all $i \in \overline{S}$. 
Thus, on the one hand, 
$W=\sum_{i=1}^n \alpha_i = \sum_{i\in S} \alpha_i \le \sum_{i\in S}w_i,$
and, on the other hand, inequality~(\ref{eq:alpha}) reduces to 
$\sum_{i\in S} w_i \le W$; 
hence $S$ is a feasible solution to the Subset Sum problem~(\ref{eq:subsetsum}). 
\end{proof}

\section{Soft-CFLP on graphs of fixed treewidth}\label{sec:tw}

In this section we show that Soft-CFLP  can be solved in pseudopolynomial time 
on graphs with constant treewidth even in case of non-uniform capacities. 
To that end, we give a straightforward 
pseudopolynomial-time reduction from Soft-CFLP to the so-called 
Restricted Facility Location Problem (RFLP)
studied in \cite{GT21}.  
The difference between RFLP and CFLP with hard capacities is that in RFLP the facilities 
have unbounded capacities, while for each edge~$e$ 
its capacity $q(e) \in \mathbb N \cup \{0, \infty\}$ is given, 
and the total amount of product transported along each edge $e$ 
in the solution cannot exceed~$q(e)$. 
For the multiple allocation RFLP on graphs of constant treewidth 
paper~\cite{GT21} proposed a pseudopolynomial-time algorithm 
based on dynamic programming on a tree decomposition.

\begin{proposition}{\cite[Theorem~1]{GT21}}
\label{prop:RFLP}
Multiple allocation RFLP can be solved in $O(N \cdot D^{2\text{tw}})$-time,
where $N$ is the number of vertices in the input graph $G$, $\text{tw}$ 
is the treewidth of $G$ and $D = \min\{ \sum_{j=1}^n b_j,$ $ \max_{e\in E} q(e) \}$. 
\end{proposition}

\begin{theorem}\label{thm:tw}
Multiple-allocation Soft-CFLP on graphs of constant positive treewidth 
admits a pseudo\-polynomial-time algorithm.
\end{theorem}
\begin{proof}
Consider an instance 
$I = (G, v_F, v_C, \{f_i\}_{i=1}^m, \{a_i\}_{i=1}^m, \{b_j\}_{j=1}^n)$ 
of the Soft-CFLP. 
Let $B = \sum_{j=1}^n b_j$ be the total client demand. 
Note that in $I$ it is suboptimal to open more than 
$m_i = \lceil B / a_i \rceil$ facilities of type $i$ for each $i = 1,\dots, m$, 
since their total capacity $a_i \cdot \lceil B / a_i \rceil$ 
is already enough to serve the total client demand from~$v_F(i)$.  

Given~$I$, construct an instance 
$I' = (G', v'_F,v'_C, \{f'_i\}_{i=1}^{m'},\{q(e)\}$, $\{b_j\}_{j=1}^n)$ 
of RFLP as follows. 
To obtain graph $G'$, take graph~$G$ and 
for each vertex $v_i = v_F(i) \in V$ 
associated with facilities of type $i\in \{1, \dots, m\}$,
add new vertices $v^1_i, \dots,v^{m_i}_i $ 
each connected by a zero-cost edge with $v_i$.
For each edge $e \in E(G')$, if $e=\{v_i, v^k_i\}$ 
set its capacity $q(e) = a_i$, 
$i=1, \dots, m$, $k = 1, \dots, m_i$, 
and $q(e) = \infty$, otherwise.  
At each vertex $v^k_i$ in $I'$ it is allowed to 
open a facility of unbounded capacity at cost $f_i$, 
$i=1, \dots, m$, $k=1, \dots, m_i$. 

A facility opened at $v^k_i$ at cost $f_i$ in  
$I'$ 
can provide at most $a_i$ product to the solution, 
since it is connected to the rest of $G'$ 
through a single edge of capacity~$a_i$;
this product can then be passed to vertex $v_i$ at zero cost.
This is equivalent to opening one copy of $i$-th type facility
with capacity $a_i$ at vertex $v_i$ in $I$.   
For each $i=1, \dots, m$, the instance 
$I'$ contains $m_i$ such vertices  $v^1_i, \dots,v^{m_i}_i $, 
while, as noted above, an optimal solution to $I$ 
opens at most $m_i$ facilities at $v_i$.

Hence, instance	$I$ of Soft-CFLP reduces in 
$O(\sum_{i=1}^m m_i) = O(mB)$ time 
to an equivalent instance $I'$ of RFLP, 
which by Proposition~\ref{prop:RFLP} is solvable in 
$O(|V(G')| \cdot B^{2\text{tw}(G')}) =
O((|V(G)|+mB) \cdot B^{2\text{tw}(G)})$ time. 
To see that  $\text{tw}(G') = \text{tw}(G)$, 
take a tree decomposition  $T$ of $G$ and for each $v_i \in \mathcal F$ 
choose some bag $X_i \in T$ containing $v_i$  
and attach to $X_i$ an edge leading to a 
new bag $X_{i,k} = \{ v_i, v^k_i\}$ for each $k=1, \dots,m_i$. 
This yields a valid tree decomposition $T'$ of $G'$. 
Since every new bag has size 2, and any tree decomposition of a 
graph with edges must contain a bag of size at least 2, 
the maximum bag size remains unchanged. 
Thus, $\text{tw}(G') = \text{tw}(G)$. 
\end{proof}

\section{Soft-UCFLP on a path}\label{sec:path}

Paper~\cite{AGK09} proposed a polynomial-time dynamic programming algorithm 
for the UCFLP with hard capacities on a path. 
We adapt this approach to the
soft-capacitated setting with two main modifications. 
First, the dynamic subprogram in~\cite{AGK09}
enumerates the number of open facilities, which is bounded by $m$ 
in the hard-capacitated setting.
In the soft-capacitated setting, however, $m$ is the number of facility types, 
and arbitrarily many facilities of each type can be opened. 
Serving total demand requires at least $\lceil\sum_{j=1}^n b_j/a\rceil$ facilities,
a number that may be exponential in the input
length, if there are demands $b_j \gg a$. 
We address this by separately serving most of each large demand
before running the dynamic program. 
Second, we use simpler dynamic programming sub\-routines, 
since we no longer need to enforce that at most one facility of each type is opened. 

\subsection{Properties of the optimal solution}\label{sec:path1}

In this section, we establish properties of optimal solutions to the
Soft-UCFLP on a path that will lead to a polynomial-time algorithm
in Section~\ref{sec:path2}.
First, in Lemma~\ref{lem:new-prop}, we prove that there exists a
structured optimal solution in which the clients can be partitioned
into consecutive segments, each served by its own facilities, with
noncrossing deliveries and at most one underutilized facility per
segment.
This structure will be used to derive the dynamic programming
recurrences. However, evaluating these recurrences 
will require a subroutine that enumera\-tes
possible numbers of open facilities; without reducing large demands,
this range may be exponential in the input length.
To bound this range, Lemma~\ref{lem:client-reduction}, using
Lemma~\ref{lem:independent}, shows that, in an optimal solution
for each client $j$ with demand $b_j\ge 3a$, we can select in polynomial time
one facility type whose fully utilized copies serve enough of $j$'s
demand to leave less than $3a$ units.
The dynamic program will then be able to solve the instance
with remaining demands in polynomial time.

To simplify the discussion, we first preprocess the initial 
path $G=(V,E)$ so that each vertex
contains exactly one facility type or one client. 
To that end, we keep only vertices containing a facility type or a client 
and join each pair of consecutive remaining vertices by an 
edge whose cost equals their distance in the original path. 
Then we replace each remaining vertex 
containing more than one facility types and/or clients 
by a path of several vertices joined by edges of zero cost, with one
facility type or client assigned to each new vertex. 
This preprocessing preserves all facility-to-client distances and
takes linear time. By a slight abuse of notation, we denote the
resulting path by $G=(V,E)$. We relabel its vertices, facility types,
and clients in left-to-right order. From now on, let
$V=\{1,\ldots,m+n\}$, let
$\mathcal F=\{v_1,\ldots,v_m\} \subset V$ be the facility vertices, and let
$\mathcal C=\{u_1,\ldots,u_n\}  \subset V$ be the client vertices, where
$\mathcal F\cap\mathcal C=\varnothing$ and
$V=\mathcal F\cup\mathcal C$.

Following \cite{AGK09}, for $1 \le j' \le j'' \le n$, we call the set 
$\{u_{j'},u_{j'+1},\ldots,u_{j''}\}$ the client segment $[j',j'']$.
Similarly, for $1 \le i' \le i'' \le m$, we call the set
$\{v_{i'},v_{i'+1},\ldots,v_{i''}\}$ the facility type segment
$[i',i'']$.

In our proof of Lemma~\ref{lem:new-prop}, we will use the following
structural result from~\cite{AGK09} for the hard-capacitated UCFLP
on a path, in which at most one facility of each type is allowed to be opened.

\begin{proposition}[\cite{AGK09}]\label{lem:old-prop}
The UCFLP with hard capacities on a path has an optimal solution $(y,x)$ 
satisfying:
\begin{itemize}
	\item[$(1^0)$] For any facilities $i',i'' \in \{1, \dots, m\}$ and clients $j',j'' \in \{1, \dots, n\}$ 	
	such that $i' < i''$ and $j' < j''$ it should be $x_{i'j''}=0$, or $x_{i''j'} = 0$, or both.
	
	\item[$(2^0)$] For any underutilized facilities $i'$ and $i''$, facility segment $[i'; i'']$
	contains open facilities number $i^*$ and $i^{**}$ such that they don't share a client and
	there are no open facilities in the segment $[i^* + 1; i^{**}- 1]$.	
\end{itemize}
\end{proposition}
From the property $(1^0)$ it follows that  
each open facility serves a contiguous client segment $[j_{\ell},j_r]$
and may  share with other open facilities only clients on the boundaries of this segment,
that is, clients $j_{\ell}$ and $j_r$. From properties~$(1^0)$ and~$(2^0)$ 
it follows that the set of all open facilities can be decomposed into
non-intersecting facility segments, each containing at most one underutilized
facility, and such that facility segments do not share clients with each other.

For the soft-capacitated setting, we need to decompose only the client set 
into non-intersecting segments, while different segments can be served by distinct
facilities of the same type.
\begin{lemma}\label{lem:new-prop}
The Soft-UCFLP on a path has an optimal solution $(y,x)$,
in which the set of clients can be partitioned into 
non-intersecting segments where for each such segment $[j',j'']$:
\begin{itemize}	
	\item[$(0^*)$]  its demand is fully served by a subset 
	$\sigma_{j',j''}$ of individual open facilities, 
	each of which does not serve clients outside of $[j',j'']$;
	
	\item[$(1^*)$] for any facility types $i_1,i_2 \in \{1, \dots, m\}$  
	and clients $j_1, j_2 \in [j',j'']$ 	
	with $i_1 < i_2$ and $j_1 < j_2$, it is $x_{i_1j_2}=0$, or $x_{i_2j_1} = 0$, or both;
	
	\item[$(2^*)$] there is at most one underutilized facility in  $\sigma_{j',j''}$.
\end{itemize}
\end{lemma}

\begin{proof}
Let $B = \sum_{j=1}^nb_j$ be the total client demand. Clearly, it is 
suboptimal to open more than  $\lceil B / a \rceil$ facilities of type $i$ 
for each $i = 1,\dots, m$, since the total capacity of $\lceil B / a \rceil$ 
facilities of type $i$ is already enough to serve total client demand from vertex $v_F(i)$.  
Consider the following straightforward pseudopolynomial
reduction from an instance $\mathcal I$ of the Soft-UCFLP on a path 
to an equivalent instance $\mathcal I'$ of the UCFLP on a path with hard capacities: 
replace each facility location $v_F(i)$ in $\mathcal I$ by a 
path $P_i = \{v_{i_1}, v_{i_2}, \dots, v_{i_{\lceil B/ a \rceil}}\}$
with zero cost edges and $\lceil B/ a \rceil$ vertices, 
in each of which at most one facility of type $i$ is allowed to be open.
By Proposition~\ref{lem:old-prop}, there is an optimal solution $(y',x')$ 
for $\mathcal I'$, where $y'=(y'_{i_k})$ and $x'=(x'_{i_kj})$,  
that satisfies properties $(1^0)$ and $(2^0)$, and thus, 
properties $(0^*)$--$(2^*)$ are satisfied as well. 
Then, a solution $(y,x)$ for $\mathcal I$ with 
$x_{ij} = \sum_{k=1}^{\lceil B/ a \rceil} x'_{i_kj}$ and 
$y_i = \sum_{k=1}^{\lceil B/ a \rceil} y'_{i_k}$, 
will have the same total cost and satisfy~$(0^*)$--$(2^*)$.
\end{proof}

Next, we show that one can always choose the type of a
facility with prescribed deliveries independently of the rest of the
solution. 

\begin{lemma}\label{lem:independent}
Let $\alpha_1, \dots, \alpha_k \in \mathbb N$ satisfy 
$\sum_{p=1}^k\alpha_p\le a$.
Suppose that, in a feasible solution to Soft-UCFLP, one open facility serves
exactly $\alpha_p$ demand units of client $j_p$, for each $p=1,\ldots,k$, 
and does not serve any other demand.
Replacing this facility by one facility of type
\begin{equation}\label{eq:i*}
	i^*= \arg\min_{1\le i\le m}
	\bigl\{f_i+\sum_{p=1}^k
	\alpha_p\,d(v_i,u_{j_p})\bigr\}
\end{equation}
preserves feasibility and does not increase the cost of solution.
\end{lemma}
\begin{proof}
The new facility has sufficient capacity to supply the same amounts
to clients $j_1,\ldots,j_k$. Since the original facility serves no
other clients and any number of facilities of each type may be
opened, all other facilities and their deliveries remain unchanged. 
The replacement does not increase the solution cost 
by the choice of \eqref{eq:i*}.
\end{proof}

Finally, we show how to deal with large demands.
\begin{lemma}\label{lem:client-reduction}
Let $I$ be an instance of the Soft-UCFLP on a path, and let $I'$
be obtained from $I$ by replacing each demand $b_j$ with
$$b'_j=\min\{b_j,\,2a+(b_j\bmod a)\}.$$
One can find facility types $i^{(j)}$ in polynomial time so that
an optimal solution to $I$ contains, for every client $j$ with $b'_j<b_j$,
$(b_j-b'_j)/a$ facilities of type~$i^{(j)}$, each sending its full capacity to $j$. 
Opening these facilities and making the corresponding
deliveries extends any optimal solution to $I'$ into an optimal
solution to $I$.
\end{lemma}

\begin{proof}
By Lemma~\ref{lem:new-prop}, there exists an optimal 
solution to the instance $I$ that satisfies $(0^*)$--$(2^*)$.	
Let client $j$ with $b_j \ge 3a$ in this solution be jointly served by $p \ge 2$ 
facility types $i_1< i_2< \dots <i_p$ in the path order. 
By Proposition~\ref{rem:underutilized-client}, we can redistribute the deliveries 
in this solution, so that at most one of the open facilities 
already serving $j$ is underutilized. 
This preserves property~$(1^*)$ since no new positive
entries of $x = (x_{ij})$ are introduced. Let $0\le q < a$ be the amount of 
product this underutilized facility sends to $j$.  Among the rest facilities serving $j$, 
let there be $s$ facilities that send their full capacity to~$j$. 
By~$(1^*)$, facilities of types $i_2, \dots, i_{p-1}$ can serve only client $j$, 
so their deliveries are already accounted for above. There can also be one fully 
utilized facility of each type $i_1$ and $i_p$ that serves not only~$j$; 
let $0\le\alpha_1 < a$ and $0\le\alpha_p < a$ be the units of product $j$ receives from these facilities.
Thus, from $b_j = \alpha_1 + \alpha_p + q + a\cdot s$  
with $\alpha_1, \alpha_p, q < a$, we get
$$ s =  b_j/a  - \big( \alpha_1 + \alpha_p + q \big)/a > \lfloor b_j/a \rfloor - 3,$$
and since $s$ is integer, $s \ge \lfloor b_j/a \rfloor - 2 = (b_j - b'_j)/a.$

By Lemma~\ref{lem:independent}, we can in polynomial time and 
no cost increase replace each of $(b_j - b'_j)/a$ facilities serving $j$ 
at their full capacity with a facility of type
\begin{equation}\label{eq:i(j)}
	i^{(j)} = \arg\min_{1 \le i \le m} \{ f_{i} + a \cdot d(v_i,u_j) \}.
\end{equation} 
Removing these facilities and their
deliveries, leaves a feasible solution to~$I'$.	
This remaining solution is optimal for $I'$, otherwise, replacing
it by a cheaper solution to $I'$ and adding back the removed
facilities and deliveries would give a cheaper solution to  $I$.
The cost of adding them back depends only on the chosen types
$i^{(j)}$, and not on the solution to $I'$. Hence they can be added
to any optimal solution to $I'$ in order to obtain an optimal solution to $I$.	
\end{proof}

\subsection{Dynamic programming algorithm}\label{sec:path2}

Let $R(j)$ be the cost of an optimal solution satisfying 
$(0^*)$--$(2^*)$ in a sub-problem 
with the set of clients $\{1, \dots, j\}$ 
and facility types $\{1, \dots, m\}$. 
Let $Q(j',j)$ 
be the cost of an optimal solution in a 
subproblem~$\Pi_{j',j}$ with the set of clients
$[j',j]$ and facility types $\{1, \dots, m\}$, 
such that $[j',j]$ is served by the best
possible facility subset $\sigma_{j',j}$ containing at most one underutilized facility. 
Then, by Lemma~\ref{lem:new-prop}, for each $j=1, \dots, n$:
\begin{gather}\label{eq:DP}
R(j) = \min_{1\le j' \le j }\{R(j'-1) + Q(j',j)\}, \quad R(0)=0,
\end{gather}
and $R(n)$ is the cost of the optimal solution to Soft-UCFLP on a path with $n$ clients and $m$ 
facility types. 

\smallskip
The rest of this subsection is devoted to 
deriving recurrence relations to compute values $Q(j',j'')$ for all $1 \le j' \le j'' \le n$.

\subsubsection{Solving the subproblem $\Pi_{j',j''}$}\label{sec:Pi}
\begin{figure}[t] 
	\begin{center}
		\includegraphics[width=0.75\textwidth, height=0.2\textheight]{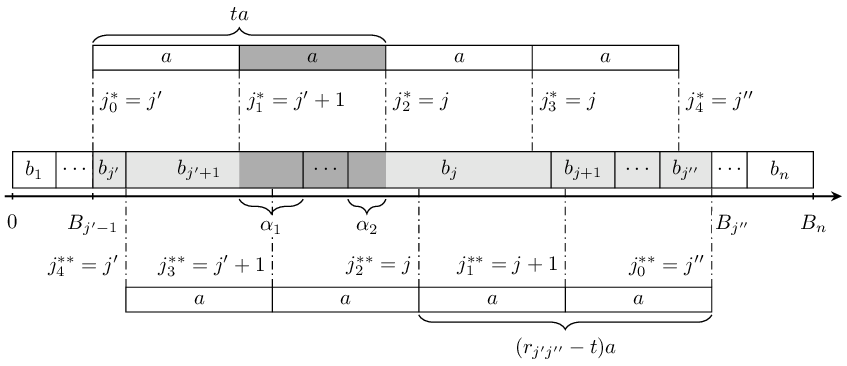}
	\end{center}
	\caption{Serving the client segment $[j',j'']$ in $\Pi_{j',j''}$.
		Rectangles in the middle stand for client demands. 
		Rectangles on top (bottom) represent the service 
		intervals of the left (right) fully utilized facilities.
		Here $\alpha_1= B_{j',j'+1}-(t-1)a$ and $\alpha_2 = ta-B_{j',j-1}$; 
		ordered multisets of clients 
		$T^L_{j'} =(j^*_0 = j', j^*_1 = j'+1, j^*_2 = j, j^*_3 = j,  j^*_4 = j'')$ 
		and 
		$T^R_{j''} = (j^{**}_0 = j'', j^{**}_1 = j+1, 
		j^{**}_2 = j, j^{**}_3 = j'+1, j^{**}_4 = j')$.
	}
	\label{fig:TL-TR}
\end{figure}

Let $B_0=0$ and $B_j=\sum_{\ell=1}^j b_\ell$ for
$j=1,\ldots,n$.
Consider the interval $[0,B_n]$, see
Fig.~\ref{fig:TL-TR}, whose length equals the total client
demand. By Lemma~\ref{lem:new-prop}, there is an optimal
solution to the Soft-UCFLP on a path where property~$(1^*)$ is
satisfied, that is, client serving is sequential in the
path order. Thus, we arrange the client demands
consecutively along this interval in client order and
refer to the resulting coordinate axis as the
\emph{cumulative-demand axis}.
The demand of client $j$ then occupies
$[B_{j-1},B_j]$, an interval of length $b_j$.
Any subinterval of $[0,B_n]$ represents a consecutive
portion of demand, possibly containing only part of
the demand of its boundary clients.

We first express $Q(j',j'')$ in terms of the costs of
serving three demand intervals. We then show how to
compute these costs.

\textbf{Decomposing the demand of $[j',j'']$.}
Fix $1\le j'\le j''\le n$ and let $B_{j',j''}=B_{j''}-B_{j'-1}$ denote the 
total demand of the client segment $[j',j'']$, 
\[r_{j'j''}=\left\lfloor B_{j',j''}/a\right\rfloor,\qquad
q_{j'j''}=B_{j',j''}-r_{j'j''} \cdot a.
\]
By definition, any feasible solution to
$\Pi_{j',j''}$ contains at most one under\-utilized
facility. Hence such a solution uses $r_{j',j''}$ fully utilized
facilities and, if $q_{j'j''}>0$, one additional facility
delivering exactly $q_{j'j''}$ units.

We call a demand interval of length $a$ served by one
fully utilized facility a \emph{full block}.
Since by Lemma~\ref{lem:new-prop}, there is an optimal solution to $\Pi_{j',j''}$
with consecutive service, for some $t\in\{0,\ldots,r\}$
the demand interval $[B_{j'-1},B_{j''}]$ is partitioned,
from left to right, into $t$ full blocks, a residual
block of length $q_{j'j''}$, if $q_{j'j''}>0$, 
and $r_{j'j''}-t$ full blocks.
Each full block is served by a separate fully utilized
facility, and the residual block, when present, is
served by one underutilized facility.
All these facilities satisfy
Lemma~\ref{lem:independent}, so their optimal types
can be found independently.
From this we construct the dynamic programming routine
for $Q(j',j'')$.

Let $G^L_{j'}(t)$ be the minimum total cost of serving
the $t$ full blocks from the left:
$$
[B_{j'-1}+(p-1)a,\;B_{j'-1}+pa]
\qquad p=1,\ldots,t,
$$
with a separate facility assigned to each block.
Similarly, let $G^R_{j''}(t)$ be the minimum total cost
of serving the $r_{j',j''}-t$ full blocks from the right:
$$
[B_{j''}-pa,\;B_{j''}-(p-1)a]
\qquad p=1,\ldots,r_{j',j''}-t,
$$
with a separate facility assigned to each block.

For $q_{j'j''}\ge0$, let $S_{j',j''}(t)$ be the minimum cost of
serving the residual interval
$
[B_{j'-1}+ta,\;B_{j'-1}+ta+q_{j',j''}]
$
by one underutilized facility. 

Then
\begin{equation}\label{eq:Q}
Q(j',j'')
=
\min_{0\le t\le r}
\left\{
G^L_{j'}(t)+S_{j',j''}(t)+G^R_{j''}(t)
\right\}.
\end{equation}

\textbf{Optimally serving the left block.}
Let $C(i,j) = \sum_{k=1}^j d(v_i,u_k) \cdot b_k$ be 
the transportation cost of serving all clients in $[1,j]$ 
from location $i\in \{1, \dots, m\}$, with $C(i,0)=0$.

Following \cite{AGK09}, we introduce  an ordered non-decreasing multiset of 
clients $T^L_{j'} = (j^*_{1}, \dots, j^*_{r'})$, 
where $r' = \lfloor B_{j',n}/a \rfloor$, $j^*_1 = j'$ and  $j^*_p$ 
for each $p \in \{1, \dots, r'\}$ identifies the right-most client 
in $\{j', \dots, n\}$ whose demand interval
contains the full block's boundary $B_{j'-1}+pa$:
$$B_{j', j^*_{p} -1} < pa \le B_{j', j^*_{p}}, \quad 1\le p \le r'.$$ 
Note that a client $j\ge j'$ may appear in $T^L_{j'}$ several times.

The $p$-th full block $[B_{j'-1}+(p-1)a, B_{j'-1}+pa]$  of length $a$
contains the full demands of client segment $[j^*_{p-1}+1, j^*_{p}-1]$ 
together with a suffix  $(B_{j',j^*_{p-1}} - (p-1)a)$ of  $j^*_{p-1}$-th 
client demand and a prefix $(pa - B_{j',j^*_{p}-1})$ of $j^*_{p}$-th client demand;
see Fig~\ref{fig:TL-TR}. Let 
$g^L_{j'}(i,p)$ be the cost of serving the $p$-th full block 
by one fully utilized facility located at $i$. Then 
\begin{equation}\label{eq:gLj'ti}
\begin{gathered}
	g^L_{j'}(i,p) = f_i + C(i, j^*_{p}-1) - C(i,j^*_{p-1})+ \\
	\bigl(B_{j', j^*_{p-1}} - (p-1)a\bigr) d(v_i, u_{j^*_{p-1}}) + 
	\bigl(pa - B_{j',j^*_{p}-1}\bigr) d(v_i, u_{j^*_{p}}).	
\end{gathered}
\end{equation}	
In case $j^*_{p-1} = j^*_p$, it  should simply be 
$g^L_{j'}(i,p) = f_i + a \cdot d(v_i, u_{j^*_p})$, 
but formula~\eqref{eq:gLj'ti} remains valid. 
By Lemma~\ref{lem:independent}, the minimum cost of serving this block 
can be found independently as
\begin{equation}
\label{eq:gLj't}g^L_{j'}(p) = \min_{1\le i\le m} g^L_{j'}(i,p),
\end{equation}
and the minimum cost of serving the first $t$ full blocks 
by a set of fully-utilized facilities is simply
\begin{equation}\label{eq:GL}
G^L_{j'}(0)=0, \quad G^L_{j'}(t) = \sum_{p=1}^t g^L_{j'}(p) = G^L_{j'}(t-1) + g^L_{j'}(t) \quad t = 1, \dots, r'.
\end{equation}

\textbf{Optimally serving the right block.}
Similarly, for a fixed \(j''\) consider the ordered non-increasing multiset of clients
$
T^R_{j''}=(j^{**}_0,\dots,j^{**}_{r''})$, where $r''=\lfloor B_{j''}/a\rfloor$,
$j^{**}_0:=j''$, and $j^{**}_p$ for each $p \in \{1, \dots, r''\}$ 
identifies the left-most client in $\{1, \dots, j''\}$
whose demand interval
contains the full block's boundary $B_{j''}-pa$: 
$$
B_{j^{**}_p, \, j''}<pa\le B_{j^{**}_{p-1},j''},
\qquad p=1,\dots,r''.
$$

The $p$-th full block from the right,  $[B_{j''}-pa,\; B_{j''}-(p-1)a]$,
contains the full demands of clients $[j^{**}_p+1,\; j^{**}_{p-1}-1],$
together with a suffix $
pa-B_{j^{**}_p+1,\,j''}$ of the demand of client $j^{**}_p$
and a prefix $B_{j^{**}_{p-1},\,j''}-(p-1)a$ 
of the demand of client $j^{**}_{p-1}$. 
Let $g^R_{j''}(p)$ be the minimum cost of serving this block. Then
\begin{equation}\label{eq:gRj''t}
\begin{gathered}
	g^R_{j''}(p)=\;\min_{1\le i\le m} \{ f_i + C(i,j^{**}_{p-1}-1)-C(i,j^{**}_p) + \\
	\bigl(pa-B_{j^{**}_p+1,\,j''}\bigr)d(v_i,u_{j^{**}_p}) + 
	\bigl(B_{j^{**}_{p-1},\,j''}-(p-1)a\bigr)d(v_i,u_{j^{**}_{p-1}}) \},
\end{gathered}
\end{equation}
and the minimum cost of serving $r''-t$ full blocks form the right is
\begin{equation}\label{eq:GR}
G^R_{j''}(r'')=0, \quad G^R_{j''}(t)=\sum_{p=t+1}^{r''} g^R_{j''}(p)
=G^R_{j''}(t+1)+g^R_{j''}(t+1),
\quad t=r''-1, \dots, 0.
\end{equation}

\textbf{Optimally serving the residual block.} 
Set $r = r_{j'j''} = \lfloor B_{j',j''}/a \rfloor$. 
The optimal cost of serving  the residual block 
$[B_{j'-1} + ta , B_{j'-1} + ta +q_{j'j''}]$ from an underutilized facility is
\begin{gather}\label{eq:S}
\begin{gathered}
	S_{j'j''}(t) = \min_{1\le i \le m} \Bigl\{f_i + 
	(C(i,j^{**}_{r-t}-1) - C(i,j^{*}_{t})) \, + \\
	\bigl(B_{j',j^*_{t}} - ta \bigr) d(v_{i}, u_{j^*_{t}})+ 
	\bigl(B_{j^{**}_{r-t},j''} - (r-t)a\bigr)d(v_{i}, u_{j^{**}_{r-t}})\Bigr\}.
\end{gathered}
\end{gather}

\subsection{Time complexity}
We start by proving
a technical lemma that allows to reduce the running time of dynamic programming subroutines \eqref{eq:i(j)}, \eqref{eq:gLj'ti}-\eqref{eq:gLj't}, 
\eqref{eq:gRj''t}, and \eqref{eq:S}, by one order of magnitude.

\begin{lemma}\label{lem:fast-dp}
Let
$
B_j=\sum_{k=1}^j b_k,\,
C(i,j)=\sum_{k=1}^j d(v_i,u_k)b_k,
$
with $B_0=C(i,0)=0$.
Let
$
T=(j^1_{1},j^2_{1},\ldots,j^{1}_{r},j^2_{r})
$
be a nondecreasing  multiset of client indices, where
$r=O(n)$.
For each $p=1,\ldots,r$, let
$\alpha_1(p),\alpha_2(p)$ be available in $O(1)$
time and satisfy
\begin{equation}\label{eq:gamma}
	B_{j^2_p-1}-B_{j^1_p}
	+\alpha_1(p)+\alpha_2(p)=\gamma
\end{equation}
where $\gamma>0$ is independent of $p$.
Define
$$
H(i,p)
=
f_i+C(i,j^2_p-1)-C(i,j^1_p)
+\alpha_1(p)d(v_i,u_{j^1_p})
+\alpha_2(p)d(v_i,u_{j^2_p}).
$$
If all distances $d(u,v)$ and values $C(i,j)$ are
accessible in $O(1)$ time, then all values
\begin{itemize}
	\item[(i)]
	$i^{(j)}\in \arg\min_{1\le i\le m}
	\{f_i+a\cdot d(v_i,u_j)\}$, for $j=1,\ldots,n$;
	\item[(ii)]
	$H(p)=\min_{1\le i\le m}H(i,p)$, for $p=1,\ldots,r$,
\end{itemize}
can be found in total $O(m+n)$ time.
\end{lemma}

\begin{proof}
For any fixed $\lambda$, in a left-to-right and a
right-to-left scan compute, together with their minimizers,
$$
F^-(u, \lambda)=\min_{i: v_i\le u}(f_i-\lambda \cdot d(1,v_i)),
\qquad
F^+(u, \lambda)=\min_{i:v_i\ge u}(f_i+\lambda \cdot d(1,v_i))
$$
for every vertex $u \in V$ in $O(|V|)=O(m+n)$ time. Indeed, initialize
both running minima to $+\infty$. For $F^-(u, \lambda)$ in the
left-to-right scan, update the minimum of $f_i-\lambda \cdot d(1,v_i)$
whenever a facility vertex $v_i$ is encountered, and record its
current value at every vertex $u$. The right-to-left scan does the
same for $f_i+\lambda \cdot d(1,v_i)$. Store the attaining index with each
minimum. Each vertex is processed once in each scan.

For claim~(i) we express
$d(v_i,u_j)=|d(1,u_j)-d(1,v_i)|$ and get
\begin{gather*}
	\min_{1\le i\le m}
	\{f_i+a \,d(v_i,u_j)\} =
	\min\bigl\{ 
	\min_{i: v_i \le u_j}\{ f_{i} + a\, d(v_i,u_j)\}, \;
	\min_{i: v_i \ge u_j}\{ f_{i} + a\,  d(v_i,u_j)  
	\bigr\} \\
	=\min\{	F^-(u_j,a) +  a\, d(1,u_j) , 
	F^+(u_j,a) - a\, d(1,u_j)\},
\end{gather*}
The stored index corresponding to the smaller term
gives $i^{(j)}$ with ties resolved arbitrarily.
Thus, after the scans for $\lambda=a$, all required
indices are obtained in $O(n)$ additional time.

To prove (ii), compute 
$$ D(0) = 0, 
\quad D(j)=\sum_{k=1}^j b_k \cdot d(1,u_k) = 
D(j-1) + b_j \cdot d(1,u_j), \quad j=1,\ldots,n,$$
in total $O(n)$ time. For $1\le p\le r$, set
$$h_p=
D(j^2_{p}-1)-D(j^1_{p})
+\alpha_1(p)d(1,u_{j^1_{p}})
+\alpha_2(p)d(1,u_{j^2_p}),$$
each $h_p$ is available in $O(1)$ time. Expressing
$d(v_i,u_j)=|d(1,u_j)-d(1,v_i)|$ in the definition of 
$H(i,p)$ and using \eqref{eq:gamma},
we get
$$
H(i,p)=
\begin{cases}
	f_i-\gamma d(1,v_i)+h_p,
	& v_i\le u_{j^1_{p}},\\
	f_i+\gamma d(1,v_i)-h_p,
	& v_i\ge u_{j^2_p}.
\end{cases}
$$
Note that these identities also hold when $j^1_p=j^2_p=j$, since
in this case
$$ \alpha_1(p)+\alpha_2(p)-b_j=\gamma,\quad
h_p=\gamma d(1,u_j),\quad 
H(i,p)=f_i+\gamma d(v_i,u_j).
$$

Consequently,
$$
H(p)=\min\biggl\{
F^-(u_{j^1_{p}}, \gamma)+h_p,\;
F^+(u_{j^2_p}, \gamma)-h_p,\;
\min_{i:\,u_{j^1_{p}}<v_i<u_{j^2_p}} H(i,p)
\biggr\},
$$
After $O(m+n)$ time scans for $\lambda=\gamma$, the first two
terms take $O(1)$ time to evaluate. 
By definition, each $H(i,p)$ in the third term takes
$O(1)$ time to evaluate. Thus, for a fixed~$p$, $H(p)$ can be found in 
$O(1+ u_{j^2_p} - u_{j^1_{p}})$ time. Since $T$ is nondecreasing, 
$j^2_p\le j^1_{p+1}$ and no vertex lies strictly between the endpoints 
of more than one pair, while pairs with $j^1_p=j^2_p$ have no interior vertices. 
Thus, the scans of all interior vertices take 
$O(|V|)$ time in total, and the overall time to compute 
$H(p)$ for all $p$ is $O(|V|+r)=O(m+n)$. 
\end{proof}

\begin{theorem}
An optimal solution to the Soft-UCFLP on a path can be found in $O(n^3 + n^2m)$ time.
\end{theorem}
\begin{proof}
The algorithm and its running time can be summarized as follows. 
First, compute the prefix distances along the path 
recursively as $d(1,v) = d(1,v-1)+c(\{v-1,v\})$ 
for all vertices $v\in V$. This takes total time $T_1 = O(|V|)=O(n+m)$. 
Now, if necessary, for any two vertices $u,v \in V$, $d(u,v) = |d(1,v) - d(1,u)|$ 
can be obtained in $O(1)$ time. Next, by Lemma~\ref{lem:client-reduction}, 
for each client $j = 1, \dots, n$ with demand at least $3a$ find
the best location~$i^{(j)}$ defined by \eqref{eq:i(j)} 
to serve certain multiple-of-$a$ part of its demand 
leaving the remaining bounded demand $b_j < 3a$. 
By Lemma~\ref{lem:fast-dp}(i) this step takes total time $T_2 =O(n+m)$.

In the reduced instance compute prefix sums $B_j = B_{j-1} + b_j$ 
in total time $T_3 =O(n)$ 
and $C(i,j) = C(i,j-1) + d(v_i,u_j)\cdot b_j$ in total time $T_4 =O(nm)$. 
Once the values $B_j$ are known, if necessary, any $B_{j',j} = B_j - B_{j'-1}$ 
can be obtained in $O(1)$ time. Note that since all demands are now 
less than $3a$,  $r_{j'j''} = \lfloor B_{j',j''}/a\rfloor < 3(j''-j') \le 3n$ 
for all $1\le j'\le j'' \le n$. 

The cost of an optimal solution to the reduced instance of Soft-UCFLP on a path 
is then computed by dynamic programming using 
relations~(\ref{eq:DP}). 
Once all values $Q(j',j'')$ are available, 
(\ref{eq:DP}) can be computed in total time $T_5=O(n^2)$.	
For each fixed pair $1\le j'\le j'' \le n$, the value $Q(j',j'')$ 
is computed by recurrence \eqref{eq:Q}, which takes $O(j''-j') = O(n)$ 
time once its terms $G^L_{j'}(t)$, $S_{j'j''}(t)$ and $G^R_{j''}(t)$ are known. 
Hence, computing all values $Q(j',j'')$ takes $T_6 =O(n^3)$ time.

Next, fix $j'\in\{1,\ldots,n\}$ and let
$r'=\lfloor B_{j',n}/a\rfloor\le 3(n-j'+1)=O(n)$.
Constructing $T^L_{j'}=(j^*_0, j^*_1\ldots,j^*_{r'})$ takes
$O(n)$ time. For $r'>0$, compute costs $g^L_{j'}(p)$,
$p=1,\ldots,r'$, defined by
\eqref{eq:gLj'ti}~--~\eqref{eq:gLj't}, in $O(m+n)$ total time by 
applying Lemma~\ref{lem:fast-dp}(ii) with $\gamma=a$, sequence
$$T = (j^1_{1},j^2_{1},\ldots,j^{1}_{r'},j^2_{r'}) \quad \text{with} \quad j^1_p = j^*_{p-1} \in T^L_{j'}, \; j^2_p = j^{*}_{p} \in T^L_{j'}, \; p= 1, \dots, r',$$
and coefficients $\alpha_1(p)=B_{j',j^*_{p-1}}-(p-1)a$ and 
$\alpha_2(p)=pa-B_{j',j^*_p-1}$.  Pairs in $T$ correspond to the candidate full blocks
in left-to-right order.
Recurrence~\eqref{eq:GL}
then computes all values $G^L_{j'}(t)$,
$t=0,\ldots,r'$, in $O(r')=O(n)$ total time.
Thus, computing values $G^L_{j'}(t)$ for all $j'$ and $t$
takes $T_7=O(n(m+n))$ time. 
Similarly, all values $G^R_{j''}(t)$ 
can be computed in total $T_8 = O(n(n+m))$ time. 

Finally, fix $1\le j'\le j''\le n$ and set
$r=r_{j'j''}\le3n$.
If $q_{j'j''}=0$, set $S_{j'j''}(t)=0$ for 
$t=0,\ldots,r$.
Otherwise, use~\eqref{eq:S} and apply Lemma~\ref{lem:fast-dp}(ii) with
$\gamma=q_{j'j''}$, sequence 
$$T = (j^1_{1},j^2_{1},\ldots,j^{1}_{r+1},j^2_{r+1}) \quad \text{with} \quad j^1_t = j^*_{t-1} \in T^L_{j'}, \; j^2_t = j^{**}_{r-t} \in T^R_{j''}, \; t= 1, \dots, r+1,$$
and coefficients 
$\alpha_1(t)=B_{j',j^*_t}-ta$ and  
$\alpha_2(t)=B_{j^{**}_{r-t},j''}-(r-t)a$.
Sequence $T$ is constructed from $T^L_{j'}$ and
$T^R_{j''}$ in $O(n)$ time. Pairs in $T$ correspond to the candidate residual blocks
in left-to-right order. Since successive blocks are
separated by gaps of length $a-q_{j'j''}>0$, the
sequence is nondecreasing.
Thus, for a fixed 	pair $(j',j'')$,  all values
$S_{j'j''}(t)$ for $t=0,\ldots,r$ can be computed in $O(m+n)$ total time, 
and
computing $S_{j'j''}(t)$ for all $j',j'',t$
requires $T_9 = O(n^3+mn^2)$ time in total.

Overall, the running-time of the algorithm is $\sum_{i=1}^9 T_i = O(n^3+n^2m)$. 
\end{proof}	 

\section{Conclusion}
In this paper, we studied the network multiple-allocation 
Soft-Capacitated Facility Location Problem 
on tree-like graphs. We proved that the Soft-UCFLP remains NP-hard on trees, showing that, 
with respect to polynomial-time solvability on trees and paths, the soft-capacitated 
setting is not much simpler than the hard-capacitated one. 
On the other hand, we obtained an $O(n^3+n^2m)$-time algorithm for the Soft-UCFLP on paths,
 where $n$ is the number of clients and $m$ is the number of facility locations. 
 We also showed that Soft-CFLP admits a 
 pseudopolynomial-time algorithm on graphs of bounded treewidth.

Theorem~\ref{thm:NPhard} in fact implies NP-hardness of the Soft-UCFLP 
on trees of pathwidth at least $2$, since the tree constructed in the 
reduction has path\-width~$2$. Graphs of pathwidth at most $1$ 
are precisely the caterpillar trees, 
a class that includes paths and stars. 
For the hard-capacitated UCFLP, NP-hardness on stars was shown in~\cite{AGTS22}; 
however, that reduction does not appear to extend to the soft-capacitated setting.
So, the complexity of the  Soft-UCFLP on stars, and more general caterpillar trees,
remains open. 
Another natural direction for the future work is improving the running time of the path
algorithm, or proving lower bounds on the running time for
this case.

\end{document}